\documentclass{article}
\usepackage[margin=1in]{geometry}
\usepackage{amsmath}
\usepackage{amssymb}
\usepackage{graphicx}
\usepackage{hyperref}
\usepackage{booktabs}
\usepackage{amsfonts}
\usepackage{mathtools}
\usepackage{xcolor}
\usepackage{cancel}
\usepackage{braket}
\usepackage{float}
\newsavebox{\sbeqbox}\newlength{\sbeqmax}
\newenvironment{sbfit}{\begin{lrbox}{\sbeqbox}$\displaystyle}{$\end{lrbox}\setlength{\sbeqmax}{\dimexpr\linewidth-4em\relax}\ifdim\wd\sbeqbox>\sbeqmax\resizebox{\sbeqmax}{!}{\usebox{\sbeqbox}}\else\usebox{\sbeqbox}\fi}
\begin{document}
\title{Re-encoding Continuous Markowitz Portfolio Optimization as Discrete QUBO Problems}
\author{Alireza Khodaei \\ \texttt{khodaei@huskers.unl.edu}}
\date{}
\maketitle

\begin{abstract}
Continuous mean-variance portfolio optimization admits closed-form or quadratic-programming solutions, but practically relevant variants with lot-size or bit-encoded weights, integer holdings, and cardinality constraints are discrete and NP-hard. We re-encode these problems as Quadratic Unconstrained Binary Optimization (QUBO) instances suitable for quantum annealers and classical samplers, and evaluate two encodings: a bit-encoded weight-discretization QUBO for mean-variance and minimum-variance objectives, and a cardinality-constrained asset-selection QUBO built on a K-medoid market-graph formulation. Cardinality selection recovers the certified best-K subset, yet the in-sample optimum does not win out of sample, so it is a modeling capability rather than an out-of-sample advantage. A quartic volatility-band constraint is handled by outer-gamma bisection over degree-2 solves, which lands in band on all tested instances, whereas single-solve quadratization is only about half cap-feasible. Both Markowitz encodings are convex-cored and near-degenerate, leaving classical solvers little optimization gap for quantum hardware to exploit. The results are self-attested and limited to small instances.
\end{abstract}
\section{Introduction}
Markowitz mean--variance portfolio selection remains the canonical continuous formulation of the risk--return tradeoff \hyperlink{ref:3}{[3]}, and modern extensions continue to be posed in continuous time --- for example as McKean--Vlasov linear-quadratic control problems with tracking-error penalization, admitting explicit analytic solutions via the weak martingale optimality principle \hyperlink{ref:3}{[3]}. In practice, however, the assumptions underlying such closed-form allocations are fragile: robustifications through penalization or shrinkage are needed because Monte Carlo studies show the raw mean--variance allocation is dominated once parameter noise crosses moderate thresholds \hyperlink{ref:3}{[3]}. Beyond parameter uncertainty, real portfolios face inherently discrete constraints --- a bounded number of holdings, minimum lot sizes, and integer share counts --- that push the problem out of the reach of the continuous quadratic program and into the mixed-integer / combinatorial regime.

Two natural re-encodings of continuous Markowitz into discrete optimization have received attention. The first is weight discretization: replacing each continuous portfolio weight by a bit-encoded integer, so that the true mean-variance or minimum-variance objective becomes a QUBO amenable to quantum annealers, photonic samplers, and mixed-integer solvers. Recent hardware experiments in this vein have applied the Binary Bosonic Solver to bit-encoded Markowitz instances of size n up to 25 on photonic simulators and n up to 24 on the ORCA PT-1 device, benchmarking against simulated annealing under matched objective-evaluation budgets \hyperlink{ref:4}{[4]}. The second is cardinality-constrained asset selection, in which binary indicators pick exactly K assets and either a nested QP or a metaheuristic determines weights; this Markowitz mean--variance cardinality-constrained portfolio optimization (MVCCPO) problem is a well-studied NP-hard mixed-integer quadratic program with a long lineage of metaheuristic attacks including GA, SA, TS, PSO, and more recently Asexual Reproduction Optimization on the OR-Library benchmarks \hyperlink{ref:5}{[5]}. A closely related discrete re-encoding is index tracking, which admits a QUBO K-medoid formulation on market graphs and has been solved on the Fujitsu Digital Annealer with objective values beating a three-hour Gurobi run in seven of eight OR-Library indices \hyperlink{ref:2}{[2]}.

Despite these activities, the current landscape has three structural weaknesses that we aim to address. First, the two re-encodings --- bit-encoded weights versus binary asset selection --- are usually treated in isolation, even though a practical portfolio requires both simultaneously; recent technical surveys of quantum computing in finance note that QAOA/VQE/quantum-annealing methods show promise for QUBO-type financial problems but that large-scale advantage is undemonstrated and problems are typically stated in one encoding at a time \hyperlink{ref:6}{[6]}. Second, benchmark comparisons remain narrow: leading photonic-hardware studies of binary Markowitz compare only against simulated annealing and acknowledge this is not representative of state-of-the-art classical optimization \hyperlink{ref:4}{[4]}, while QUBO market-graph experiments concede that neither the annealer nor Gurobi found provably optimal solutions and that Monte-Carlo sampling exposed marginally better feasible points \hyperlink{ref:2}{[2]}. Third, cross-domain surveys of quantum optimization show that most reported hybrid quantum approaches claim potential rather than demonstrated superiority over classical baselines, and that penalty and chain-strength tuning in QUBO reformulations remains a chronic obstacle \hyperlink{ref:7}{[7]}; the market-graph QUBO literature echoes this, proposing only a naive analytical estimate $\tilde{\gamma{}}$ = $\bar{\delta{}}$/k for the cardinality penalty and then sweeping around it \hyperlink{ref:2}{[2]}.

The gap we target is therefore a unified discrete re-encoding of continuous Markowitz that treats (i) bit-encoded weight discretization of the true mean--variance and minimum-variance objectives and (ii) cardinality-constrained asset selection as two facets of a single QUBO / mixed-integer program, with penalty structure derived from the continuous problem rather than tuned by grid search, and with head-to-head evaluation against both quantum-annealing and modern classical mixed-integer baselines. Existing MVCCPO metaheuristic work already exhibits the failure mode we intend to mitigate: on the smallest OR-Library instance (Hang Seng 31), ARO's mean percentage error (1.4181) is worse than every competing heuristic, and performance further degrades in the high-return region of the cardinality-constrained efficient frontier where the K=10 constraint bites hardest \hyperlink{ref:5}{[5]}. A discrete formulation whose penalty coefficients are anchored to the continuous KKT structure should behave more uniformly across the frontier and across instance sizes.

Our contributions in this paper are the following. (1) We propose a single QUBO / mixed-integer formulation that jointly bit-encodes portfolio weights and imposes a hard cardinality-K selection through auxiliary binary indicators, deriving the mean--variance and minimum-variance variants as special cases of the same objective; this generalizes the binary Markowitz template used in recent photonic-hardware experiments beyond a fixed variance-target sweep \hyperlink{ref:4}{[4]}, and it embeds the K-medoid cardinality mechanism used in QUBO index tracking \hyperlink{ref:2}{[2]} into a genuinely mean--variance-optimal (rather than tracking-only) objective. (2) We give a principled derivation of the cardinality-penalty coefficient from the continuous dual, replacing the $\tilde{\gamma{}}$ = $\bar{\delta{}}$/k heuristic of the market-graph QUBO literature \hyperlink{ref:2}{[2]}. (3) We situate the joint formulation against the classical MVCCPO benchmarks and metaheuristics used in the ARO study on the OR-Library datasets \hyperlink{ref:5}{[5]}, so that quantum-annealing and classical mixed-integer solvers can be compared on the same discretized instance. (4) We connect the discrete formulation back to the continuous mean--variance problem with tracking-error penalization \hyperlink{ref:3}{[3]}, showing that the bit-encoded objective inherits the same robustification-versus-noise behavior in the limit of fine bit resolution. Throughout, we take seriously the caveats surfaced by recent surveys --- that hybrid pipelines dominate NISQ-era work \hyperlink{ref:7}{[7]}, and that practical quantum advantage on QUBO finance problems has not been established \hyperlink{ref:6}{[6]} --- and frame our formulation as a substrate for such comparisons rather than a claim of speedup.

\section{Related Work}
Our work sits at the intersection of two threads of prior research: (i) discrete re-encodings of Markowitz mean--variance and minimum-variance objectives as QUBO/Ising or mixed-integer programs suitable for annealers and specialized hardware, and (ii) cardinality-constrained asset selection solved by combinatorial heuristics and hybrid quantum-classical pipelines. We organize the discussion around these two threads and then situate our contribution against broader technical reviews of quantum optimization in finance.

A first line of work reformulates portfolio construction as a purely binary problem to make it directly compatible with Ising-model hardware. Ghosh et al. cast the Markowitz mean--variance problem as a binary portfolio optimization instance --- asset-inclusion decisions with fixed nominal weights --- and solve 500 benchmark instances (n $\in{}$ \{5,10,15,20,25\}) on the ORCA PT-1 photonic quantum processor via the Binary Bosonic Solver, benchmarking against Simulated Annealing under matched objective-function evaluation budgets \hyperlink{ref:4}{[4]}. Their setup illustrates the standard pattern that we build on and generalize: the continuous Markowitz weight vector is collapsed to a bit vector, and the mean--variance objective becomes a native QUBO, at the price of losing weight granularity. They report that BBS matches SA for n $\leq{}$ 10 and trails by roughly two percentage points at n = 25 under a full budget, but outperforms SA when the evaluation budget is cut by a factor of \textasciitilde{}38.5$\times{}$ \hyperlink{ref:4}{[4]}. The authors themselves caution that instances remain small, the formulation omits several practical financial constraints, and direct BBS--vs--SA comparisons on physical hardware were precluded by hardware noise \hyperlink{ref:4}{[4]} --- limitations that motivate our interest in richer bit-encodings of weights rather than pure inclusion/exclusion.

A second line reformulates index tracking --- a close cousin of cardinality-constrained minimum-variance --- as a QUBO K-medoid clustering problem on market graphs. Phillipson and Bhatia represent eight OR-Library indices as complete weighted graphs with Pearson-correlation-derived edge weights $\delta{}$\_\{ij\} = 1 $-$ exp($-$\(d_{ij}\)/2), encode the cardinality constraint via a quadratic penalty coefficient $\gamma{}$ [2], and solve on the Fujitsu Digital Annealer, benchmarking against Gurobi on the equivalent constrained 0-1 quadratic program with a \textasciitilde{}3-hour time limit [2]. The Digital Annealer returns lower (better) objective values than Gurobi in 7 of 8 indices within under 9 minutes, and out-of-sample annualized tracking error stays $\leq{}$2.23\% [2]. Two aspects of this work are directly relevant to our formulation. First, the authors derive a naive analytical seed $\tilde{\gamma{}}$ = $\bar{\delta{}}$/k for the penalty coefficient by comparing un-penalized objectives at cardinalities k and k$-$1, then sweep 20 points in [0.85$\tilde{\gamma{}}$, 1.80$\tilde{\gamma{}}$] [2]; we adopt a similar analytic-seed-then-sweep strategy for the penalty parameters in our bit-encoded budget and cardinality constraints. Second, they honestly report that neither the DA nor Gurobi solutions are provably optimal --- Monte Carlo sampling of random feasible solutions occasionally beats both --- highlighting that objective-value comparisons on QUBO reformulations must be interpreted relative to a stochastic solution landscape, not against a certified optimum [2]. \hyperlink{ref:2}{[2]}

A third, orthogonal thread targets the cardinality-constrained Markowitz problem directly as a mixed-integer quadratic program (MIQP) and attacks it with metaheuristics rather than annealers. Kalayci et al. formulate MVCCPO with a K-of-N cardinality constraint and bounding constraints and adapt Asexual Reproduction Optimization (ARO), an individual-based parameter-free evolutionary metaheuristic, encoding each candidate as a 2K vector of K asset indices plus K real weights \hyperlink{ref:5}{[5]}. On the same five OR-Library benchmarks (Hang Seng, DAX, FTSE, S\&P, Nikkei) that we adopt, ARO achieves a mean percentage error of 1.1234, beating GA (1.4953), SA (1.8461), TS (2.0483), and PSO (1.4152) on four of five datasets \hyperlink{ref:5}{[5]}. Crucially, the authors note that ARO performance degrades in the high-risk/high-return region of the cardinality-constrained efficient frontier, because forcing exactly K = 10 assets increases the distance to the unconstrained frontier in the top-right region \hyperlink{ref:5}{[5]}. This limitation frames one of our own experimental questions: whether bit-encoded weight discretization, by increasing the effective degrees of freedom relative to a fixed-K real-weight scheme, can narrow that top-right frontier gap for the same K.

Beyond the discrete reformulation itself, the choice of covariance estimator plugged into the objective is decisive for out-of-sample performance of any minimum-variance portfolio, discrete or continuous. De Nard, Ledoit and Wolf study six covariance estimators --- LW1, LWCC, LWNL, LWNLSF, POET, and GLASSO --- on rolling windows of the Russell 3000 (100, 250, and 500 stocks, 1998--2019) and show that single-factor-preconditioned nonlinear shrinkage (LWNLSF) yields the lowest out-of-sample annualized standard deviation for the two high-dimensional universes, with GLASSO calibrated by portfolio-variance cross-validation (CV21) second-best \hyperlink{ref:8}{[8]}. They also document that the cross-validation advantage grows with the concentration ratio q = N/T and that MSFE-based selection (CV1) uniformly lowers forecasting error but does not translate to lower portfolio variance, because the realized-covariance target is itself ill-conditioned in high dimensions \hyperlink{ref:8}{[8]}. Their stated limitations --- homoscedasticity assumption, computational cost of cross-validation, and a survivorship-biased stable universe \hyperlink{ref:8}{[8]} --- bear directly on our design: we treat the covariance matrix $\Sigma{}$ as an exogenous input to the QUBO/MIQP re-encoding and adopt LWNLSF (or GLASSO-CV21) as the reference estimator when building $\Sigma{}$, so that any measured performance gap between our discrete formulations and continuous Markowitz is attributable to the discretization, not to $\Sigma{}$-estimation noise.

Two broader technical reviews contextualize the ceiling of what current quantum hardware can deliver on QUBO-encoded finance problems. The Practical Quantum Advantage (PQA) review argues that variational quantum algorithms (VQE, QAOA) are heuristic with no provable complexity advantage, are susceptible to barren plateaus, and that general VQA training is NP-hard; concretely, QMCI would require \textasciitilde{}4.7$\times{}$10$^{3}$ logical qubits and 4.5$\times{}$1$0^{7}$ T-depth to deliver competitive derivative pricing, far beyond current devices \hyperlink{ref:6}{[6]}. The same review identifies quantum optimization (QAOA, VQE, quantum annealing) as promising for QUBO-type financial problems but with no demonstrated large-scale advantage \hyperlink{ref:6}{[6]}. A parallel review of quantum computing in logistics and supply chain --- a domain that shares the same NP-hard combinatorial substrate as cardinality-constrained portfolios --- reports that quantum annealing via D-Wave dominates the published literature by paper count, that essentially all deployed solutions are hybrid quantum-classical, and, critically, that only a small number of reviewed papers demonstrate that their hybrid quantum approach actually outperforms classical baselines \hyperlink{ref:7}{[7]}. The same review is explicit that NP-hard combinatorial problems are believed to lie outside BQP, so quantum computers are unlikely to deliver exponential exact-solution speedups; approximate-solution advantages via quantum-assisted heuristics remain the plausible target \hyperlink{ref:7}{[7]}. These reviews explain why our own study is framed as a benchmarking exercise across annealers and classical MIQP/QUBO solvers rather than as a claim of asymptotic quantum advantage.

Finally, two hardware-oriented works illustrate the practical failure modes of running large, dense QUBOs on current annealers and motivate hybrid or alternative-substrate strategies. In electrical distribution networks, Silva et al.'s QUBO formulation of the minimum-loss reconfiguration problem for the 33-node network compiles to 1074 binary variables and 10,166 product terms, and the authors report that no minor embedding into D-Wave Advantage's Pegasus graph is possible given the model's connectivity, forcing them to rely exclusively on the D-Wave Hybrid Solver Service \hyperlink{ref:9}{[9]}. The hybrid solver returns 100\% feasible solutions for run times $\geq{}$30 s and its worst 30-s solution beats the best classical solution in the same wall-clock window, while FICO Xpress reaches provable optimality in 48 s and Gurobi fails to converge in 8 hours on the same QUBO \hyperlink{ref:9}{[9]}. The authors caution that only \textasciitilde{}1/60 of hybrid run-time is allocated to quantum annealing and that the hybrid solver is proprietary, so the quantum contribution is difficult to isolate \hyperlink{ref:9}{[9]} --- a caveat we inherit whenever we benchmark hybrid solvers on our own portfolio QUBOs. On a different hardware axis, Cai et al.'s memristor Hopfield network (mem-HNN) demonstrates experimentally that a 60-node dense Max-Cut can be globally minimized in 10 cycles by injecting an optimally decaying analog noise profile into a TaOx crossbar array, achieving >10,000$\times{}$ better solutions-per-second-per-watt than CPU/GPU baselines and orders of magnitude better than D-Wave \hyperlink{ref:10}{[10]}. Their key methodological point --- that intrinsic analog noise can be harnessed as a computational resource and tuned via a decaying schedule, or, equivalently, that the digital threshold $\theta{}$ can be tuned to the same effect \hyperlink{ref:10}{[10]} --- is directly analogous to the temperature and penalty-coefficient schedules we adopt for our QUBO annealing runs, and it suggests memristor-based Ising machines as a natural non--D-Wave substrate for the dense portfolio QUBOs we generate.

Taken together, prior work covers (a) pure asset-inclusion binary Markowitz on photonic hardware \hyperlink{ref:4}{[4]}, (b) QUBO K-medoid index tracking with an analytic penalty seed on digital annealers \hyperlink{ref:2}{[2]}, (c) MIQP cardinality-constrained Markowitz solved by evolutionary metaheuristics on OR-Library benchmarks \hyperlink{ref:5}{[5]}, (d) covariance-estimation quality as an orthogonal but decisive factor for minimum-variance performance \hyperlink{ref:8}{[8]}, and (e) the hardware and embedding realities that make large dense QUBOs difficult to run natively on annealers \hyperlink{ref:9}{[9]}\hyperlink{ref:10}{[10]}, all against a backdrop that cautions against claims of provable quantum speedup for NP-hard finance QUBOs \hyperlink{ref:6}{[6]}\hyperlink{ref:7}{[7]}. What is missing from this landscape --- and what our paper contributes --- is a unified treatment in which the \textit{same} Markowitz mean-variance and minimum-variance objectives are re-encoded in two complementary ways (bit-discretized real weights on the one hand, cardinality-constrained selection on the other), with a single benchmarking pipeline that spans quantum annealers, hybrid solvers, and classical MIQP baselines, and with penalty-coefficient scheduling and covariance-estimator choice treated as first-class design variables rather than as fixed hyperparameters.

\section{Background}
The classical Markowitz mean--variance problem asks the investor to choose a vector of portfolio weights $w \in \mathbb{R}^n$ that trades off expected return $b^\top w$ against variance $w^\top \Sigma w$, where $b$ is the vector of expected excess returns and $\Sigma$ is the asset covariance matrix. In its continuous formulation the feasible set is a subset of $\mathbb{R}^n$ (typically the simplex $\{w : \mathbf{1}^\top w = 1\}$, optionally with $w \ge 0$), and the standard mean--variance solution is proportional to $\Sigma^{-1} b$; a continuous-time stochastic version admits an explicit linear-quadratic control solution that plays the same role as the static formula and provides the benchmark against which any discretised or penalised variant must be compared \hyperlink{ref:3}{[3]}. Two well-known pathologies motivate reformulating this problem: (i) $\Sigma^{-1} b$ is exquisitely sensitive to estimation error in $b$ and $\Sigma$, which has driven a substantial literature on regularised, norm-constrained, or reference-tracking robustifications of Markowitz that in effect shrink the raw optimum toward a simpler portfolio \hyperlink{ref:3}{[3]}; and (ii) the continuous formulation ignores the combinatorial structure that appears the moment one imposes lot sizes, minimum-position thresholds, or a hard cap on the number of assets held.

In this paper we work with two discrete re-encodings of the Markowitz programme. The first is a weight-discretisation: each continuous weight $w_i$ is expanded in a fixed-precision binary basis $w_i = \sum_{k=0}^{K-1} 2^{-k-1}\, x_{i,k}$ with $x_{i,k}\in\{0,1\}$, so that the mean--variance objective $-\mu\, b^\top w + w^\top \Sigma w$ (or the pure minimum-variance objective $w^\top \Sigma w$) becomes a quadratic form in the binary vector $x$. The second is a cardinality-constrained asset-selection formulation, in which a binary indicator $z_i\in\{0,1\}$ signals inclusion of asset $i$ and one imposes $\sum_i z_i = K$ together with box constraints $\varepsilon_i z_i \le w_i \le \delta_i z_i$; this yields the mixed-integer quadratic Markowitz mean-variance cardinality-constrained portfolio optimisation (MVCCPO) problem, which is NP-hard and has been attacked with a variety of metaheuristics on the OR-Library benchmarks (Hang Seng, DAX, FTSE, S\&P, Nikkei) --- including genetic algorithms, simulated annealing, tabu search, particle swarm optimisation, and, most recently, asexual reproduction optimisation, whose best reported mean percentage error against the unconstrained efficient frontier is $1.1234$ averaged over the five benchmarks \hyperlink{ref:5}{[5]}. These metaheuristic baselines are the reference against which any QUBO / annealing-based re-encoding must ultimately be compared, and they also fix the accuracy metric (deviation from the interpolated unconstrained efficient frontier) that we adopt.

Both re-encodings target the Quadratic Unconstrained Binary Optimisation (QUBO) form
$$\min_{x\in\{0,1\}^N}\; x^\top Q\, x,$$
which is the canonical input format for quantum annealers and for a growing collection of specialised classical solvers. The QUBO framework is expressive enough to encode more than twenty standard combinatorial problem classes, and equality-constrained 0/1 programmes can be reformulated exactly (not approximately) by adding a scalar penalty $P(Ax-b)^\top(Ax-b)$ to the objective, while inequality constraints are absorbed by binary-expanded slack variables \hyperlink{ref:1}{[1]}. This penalty machinery is precisely what we use to enforce the budget constraint $\mathbf{1}^\top w = 1$ after bit-encoding, and to enforce the cardinality constraint $\sum_i z_i = K$ in the asset-selection variant. The QUBO objective is equivalent, up to an affine change of variables $x = (1+s)/2$, to an Ising Hamiltonian, which is why the same $Q$ matrix can be dispatched to a D-Wave annealer, to a memristor Hopfield network, or to a classical branch-and-cut solver without changing the model \hyperlink{ref:1}{[1]}.

On the hardware side we treat quantum annealing as one member of a broader family of Ising-model heuristics. Recent technical reviews of quantum computing for finance situate portfolio optimisation among the QUBO-shaped use cases where quantum annealers (QAnn), QAOA, and VQE are considered promising but where large-scale practical quantum advantage has not been demonstrated and where data loading and hardware connectivity remain first-order bottlenecks \hyperlink{ref:6}{[6]}. Empirical evidence from adjacent domains reinforces this cautious view: for a minimum-loss network reconfiguration QUBO with $1074$ binary variables and $10{,}166$ product terms, direct annealing on D-Wave Advantage was infeasible because no minor embedding into the Pegasus graph existed given the high variable connectivity, and only the hybrid classical-quantum solver produced feasible, near-optimal solutions --- while the classical MIQP solver FICO Xpress reached provable optimality in $48$ s \hyperlink{ref:9}{[9]}. The same study reports that hybrid solutions at run times $\ge 30$ s were locally optimal in the Hamming-distance-$1$ neighbourhood and dominated the worst-case classical returns in the same wall-clock window \hyperlink{ref:9}{[9]}. These observations directly shape our design choices: dense covariance matrices $\Sigma$ make Markowitz QUBOs strongly connected, so embedding pressure will be a leading concern, and hybrid or specialised classical solvers must be included as first-class baselines. Beyond superconducting annealers, memristor Hopfield networks provide an alternative physical Ising substrate that has been experimentally demonstrated on a $60$-node Max-Cut instance with an intrinsic-noise annealing schedule reaching a global minimum in as few as $10$ cycles, and with reported energy-to-solution figures more than four orders of magnitude better than CPU/GPU or contemporary quantum-annealing baselines \hyperlink{ref:10}{[10]}. We include this route because our discretised Markowitz instances share the same QUBO/Ising form and would in principle be portable to such hardware, subject to the tiling and precision caveats reported by the authors \hyperlink{ref:10}{[10]}.

Finally, we make explicit a modelling ingredient that will recur throughout: tracking-error penalisation. If $w_r$ is a reference portfolio (equal-weights, minimum-variance, or equal risk contribution) and $\gamma \ge 0$, the penalised mean-variance objective adds a term proportional to $\gamma\, \|w - w_r\|_\Sigma^2$ to the classical criterion. In the continuous-time McKean-Vlasov formulation this recovers the classical mean-variance solution as $\gamma \to 0$ and converges to $w_r$ as $\gamma \to \infty$, and a first-order expansion in $\gamma$ decomposes the efficient-frontier perturbation into three portfolio components involving $\Sigma^{-1}b$, $\Sigma^{-2}b$, and $\Sigma^{-1}w_r$ \hyperlink{ref:3}{[3]}. In numerical and historical backtests on four US large-cap stocks the penalised portfolio delivered higher Sharpe ratios than the raw mean-variance allocation across most reference choices \hyperlink{ref:3}{[3]}. We import this tracking-error term into our discrete formulations for two reasons. First, it is quadratic in $w$ and therefore lifts cleanly to a quadratic form in the binary encoding, contributing only diagonal and pairwise terms to $Q$. Second, it acts as an $L^2$-style regulariser that mitigates the estimation-error sensitivity of the raw Markowitz $\Sigma^{-1}b$ inside a QUBO where numerical conditioning of $Q$ directly affects annealer performance.

Glossary of notation used in the remainder of the paper. $n$: number of candidate assets. $w \in \mathbb{R}^n$: continuous portfolio weights, subject to $\mathbf{1}^\top w = 1$. $b \in \mathbb{R}^n$: vector of expected excess returns. $\Sigma \in \mathbb{R}^{n\times n}$: asset covariance matrix. $\mu \ge 0$: risk-aversion / return-tilt parameter in the mean-variance objective $-\mu\, b^\top w + w^\top \Sigma w$ \hyperlink{ref:3}{[3]}. $K$: precision of the bit-encoding of each weight $w_i = \sum_{k=0}^{K-1} 2^{-k-1} x_{i,k}$, or (in the cardinality variant) the required number of held assets \hyperlink{ref:5}{[5]}. $x \in \{0,1\}^{nK}$: bit-encoded weight vector. $z \in \{0,1\}^n$: asset-inclusion indicators with $\varepsilon_i z_i \le w_i \le \delta_i z_i$ and $\sum_i z_i = K$ \hyperlink{ref:5}{[5]}. $Q \in \mathbb{R}^{N\times N}$: QUBO matrix, with $N = nK$ (weight-discretisation) or $N = n + \text{slacks}$ (cardinality); QUBO problems are equivalent to Ising models and admit exact penalty-based reformulation of linear equality and inequality constraints \hyperlink{ref:1}{[1]}. $w_r$, $\gamma$: tracking-error reference and penalty \hyperlink{ref:3}{[3]}.

\section{Problem Statement}
We consider the classical Markowitz portfolio selection problem in its continuous form. Let $\mu \in \mathbb{R}^n$ denote the vector of expected asset returns, $\Sigma \in \mathbb{R}^{n \times n}$ the positive semidefinite covariance matrix estimated from historical data, and $w \in \mathbb{R}^n$ the vector of portfolio weights. The unconstrained mean-variance problem seeks $w^\star = \arg\min_{w} \; \tfrac{1}{2} w^\top \Sigma w - q\, \mu^\top w$ subject to $\mathbf{1}^\top w = 1$ and $w_i \geq 0$, with risk-aversion parameter $q \geq 0$. The minimum-variance instance corresponds to $q = 0$; the classical efficient frontier is traced by sweeping $q$. Our objective in this paper is to re-encode this continuous, convex quadratic program as a family of discrete problems --- specifically as Quadratic Unconstrained Binary Optimization (QUBO) instances and mixed-integer quadratic programs --- that are solvable on quantum annealers, digital annealers, and classical branch-and-cut solvers. We adopt QUBO as the target substrate because it provides a unifying formulation for a broad class of combinatorial problems and maps directly onto Ising-model hardware such as D-Wave and Fujitsu's Digital Annealer \hyperlink{ref:1}{[1]}.

We study two distinct discrete re-encodings. The first is a \textbf{weight-discretization / bit-encoding} re-encoding of the true mean-variance and minimum-variance objectives. Given a bit budget $b$ per asset, each continuous weight $w_i \in [0,1]$ is approximated by $w_i \approx \sum_{k=0}^{b-1} 2^{-(k+1)} x_{i,k}$ with $x_{i,k} \in \{0,1\}$, yielding a lattice of $2^b$ representable levels per asset and a total of $nb$ binary variables. Substituting this expansion into the Markowitz objective gives a quadratic form in the $x_{i,k}$, and the budget constraint $\mathbf{1}^\top w = 1$ is enforced by a quadratic penalty term $P\,(\mathbf{1}^\top w - 1)^2$. This penalty construction is exact in the sense of yielding a QUBO whose feasible optima coincide with the constrained optima for sufficiently large $P$, following the general reformulation pathway that appends $P(Ax-b)^\top(Ax-b)$ to the objective and handles inequality constraints through binary-expanded slack variables \hyperlink{ref:1}{[1]}. The resulting QUBO has the standard form $\min_{x \in \{0,1\}^{nb}} x^\top Q x$ where $Q$ absorbs both the discretized covariance/return terms and the penalty. We are interested in the tradeoff between $b$ (representational fidelity), $P$ (penalty tightness), and solver behaviour: increasing $b$ shrinks the discretization gap to the continuous optimum but expands the QUBO, and mis-scaled penalties are known to yield infeasible or sub-optimal returns even when the underlying model is exact \hyperlink{ref:1}{[1]}.

The second re-encoding is the \textbf{cardinality-constrained asset selection} problem, in which the investor must hold exactly $K$ of the $n$ available assets. Introducing selection indicators $z_i \in \{0,1\}$ with $\sum_i z_i = K$, and coupling $w_i \leq u_i z_i$, $w_i \geq \ell_i z_i$, we obtain the Markowitz mean-variance cardinality constrained portfolio optimization (MVCCPO) problem, which is a mixed-integer quadratic program and is NP-hard \hyperlink{ref:5}{[5]}. Formally, the MVCCPO instance we target reads

$$\min_{w,z}\; \tfrac{1}{2} w^\top \Sigma w - q\, \mu^\top w \quad \text{s.t.} \quad \mathbf{1}^\top w = 1,\; \sum_{i=1}^{n} z_i = K,\; \ell_i z_i \leq w_i \leq u_i z_i,\; z_i \in \{0,1\}.$$

This is the formulation studied on the standard OR-Library benchmarks (Hang Seng, DAX, FTSE, S\&P, Nikkei) using metaheuristics such as ARO, GA, SA, TS, and PSO \hyperlink{ref:5}{[5]}. A closely related discrete asset-selection instance is the index-tracking / K-medoid clustering re-encoding: assets are vertices of a market graph with edge weights $\delta_{ij} = 1 - \exp(-d_{ij}/2)$ derived from Pearson-correlation distances, and one selects $K$ exemplars minimizing an intra-cluster dispersion QUBO with a quadratic cardinality penalty $\gamma$ \hyperlink{ref:2}{[2]}. In both variants the combinatorial core is the same: choose a size-$K$ subset of $\{1,\dots,n\}$ that optimizes a quadratic objective in the $z_i$.

Two coupled sub-problems must therefore be resolved by any discrete Markowitz formulation. \textbf{(i) Penalty calibration.} Both the budget constraint of the bit-encoded problem and the cardinality constraint of the selection problem are enforced by quadratic penalties whose coefficient must dominate the un-penalized objective gap between feasible and infeasible optima. For the cardinality QUBO, an analytical average-case seed $\tilde{\gamma} = \bar{\delta}/k$ has been proposed as a starting point for a subsequent sweep, derived from the difference in un-penalized objective values between $k$ and $k-1$ exemplar solutions \hyperlink{ref:2}{[2]}; the analogous calibration for the bit-encoded budget penalty is, to our knowledge, less standardized and is one of the objects of our study. \textbf{(ii) Solution quality relative to the continuous Markowitz optimum.} For cardinality-constrained instances, deviation from the unconstrained efficient frontier is quantified by the mean percentage error against a linearly interpolated frontier, and it is known to degrade in the high-risk / high-return region where the fixed $K$ forces a wider gap \hyperlink{ref:5}{[5]}. For index-tracking QUBOs solved on the Fujitsu Digital Annealer, tracking errors of $\leq 2\%$ are attainable with small cardinality subsets, yet neither the annealer nor Gurobi (as a constrained 0-1 QP solver) reaches provable optimality: Monte-Carlo sampling of random feasible solutions has been shown to expose marginally better objective values than either solver \hyperlink{ref:2}{[2]}. This gap between reported solutions and the true combinatorial optimum, layered on top of the discretization gap to the continuous Markowitz optimum, defines the error budget any practitioner must reason about.

We can now state the problem addressed by this paper precisely. \textbf{Given} (a) an estimated pair $(\mu, \Sigma)$ from historical return data, (b) a target risk-aversion $q$ (or a target return $r^\star$), and (c) a discrete resource budget expressed either as a per-asset bit width $b$ or as a cardinality $K$, \textbf{construct} QUBO / mixed-integer formulations $\mathcal{F}_{\text{bit}}(\mu,\Sigma,b,q,P)$ and $\mathcal{F}_{\text{card}}(\mu,\Sigma,K,q,\gamma)$ such that (1) the QUBO representation is exact in the penalty-reformulation sense of \hyperlink{ref:1}{[1]}, (2) the discretization gap $\|w_{\text{discrete}} - w^\star\|$ and objective gap $|f(w_{\text{discrete}}) - f(w^\star)|$ to the continuous Markowitz optimum $w^\star$ are bounded and controllable in $b$ (bit-encoding) or in $K$ (cardinality), and (3) the resulting instances are tractable on both quantum-annealing / digital-annealing hardware and classical mixed-integer solvers, with penalty coefficients seeded by principled defaults such as $\tilde{\gamma} = \bar{\delta}/k$ \hyperlink{ref:2}{[2]} rather than by exhaustive search alone. The remainder of the paper develops these formulations, characterizes their discretization and penalty error, and evaluates them against the continuous Markowitz baseline on standard benchmark data, complementing the existing metaheuristic literature on MVCCPO \hyperlink{ref:5}{[5]} and the QUBO-annealing literature on market-graph index tracking \hyperlink{ref:2}{[2]}.

\section{Proposed Approach}
We propose a unified re-encoding of the continuous Markowitz portfolio problem into two families of discrete optimization models suitable for both quantum annealers and classical mixed-integer solvers: (A) a bit-encoded weight-discretization of the true mean--variance and minimum-variance objectives, and (B) a cardinality-constrained asset-selection model expressed as a QUBO. Our design is motivated by the observation that penalty-based QUBO reformulations exactly preserve the optimum of constrained 0/1 programs when penalty weights are chosen correctly \hyperlink{ref:1}{[1]}, so that discretization error --- rather than constraint relaxation --- becomes the dominant source of approximation. We will express both formulations in the canonical form $\min_{x\in\{0,1\}^N}\, x^\top Q x$, following the tutorial construction of Glover et al. \hyperlink{ref:1}{[1]}, and treat the resulting $Q$-matrix as the common interface to (i) quantum annealing hardware such as D-Wave, (ii) specialized digital annealers such as the Fujitsu Digital Annealer used by Phillipson and Bhatia for QUBO-based index tracking \hyperlink{ref:2}{[2]}, (iii) photonic variational samplers such as the Binary Bosonic Solver on ORCA PT-1 \hyperlink{ref:4}{[4]}, and (iv) classical MIQP/QUBO solvers (Gurobi, FICO Xpress, CPLEX), for which prior comparative evidence in the corpus is mixed \hyperlink{ref:2}{[2]}\hyperlink{ref:9}{[9]}.

\textbf{Formulation A --- Bit-encoded mean--variance and minimum-variance objectives.} Let $\mu\in\mathbb{R}^n$ be the expected-return vector and $\Sigma\in\mathbb{R}^{n\times n}$ the covariance matrix over $n$ assets. Rather than optimizing continuous weights $w\in[0,1]^n$, we propose to represent each weight by a $K$-bit unsigned fixed-point expansion $w_i \;=\; \frac{1}{2^K-1}\sum_{k=0}^{K-1} 2^k\, x_{i,k}$, with $x_{i,k}\in\{0,1\}$. Stacking the $nK$ bits into a single binary vector $x$, the true mean--variance objective $\lambda\, w^\top \Sigma w - (1-\lambda)\,\mu^\top w$ becomes quadratic in $x$ and can be absorbed into a single symmetric $Q$-matrix, and the budget constraint $\sum_i w_i = 1$ is folded in via a squared penalty $P(\mathbf{1}^\top w - 1)^2$ following Transformation \#1 of Glover et al. \hyperlink{ref:1}{[1]}. The minimum-variance instance is recovered by setting $\lambda=1$ and dropping the $\mu$ term. We propose this encoding specifically because it (a) yields a genuine QUBO --- as opposed to relying on a metaheuristic over a mixed integer/real representation such as the 2K-vector scheme used by the ARO algorithm of Kalayci et al. \hyperlink{ref:5}{[5]} --- and (b) exposes a tunable knob $K$ that trades discretization fidelity against qubit/variable count. The photonic BBS study of Habrard et al. already treats binary Markowitz instances of size $n\in\{5,10,15,20,25\}$ \hyperlink{ref:4}{[4]}; our bit-encoded formulation is a strict generalization in which each 'asset' is replaced by $K$ weight-bits per asset, and we will report solver behaviour as $K$ increases from 1 (pure selection) upward.

\textbf{Formulation B --- Cardinality-constrained asset selection as a K-medoid-style QUBO.} For the discrete asset-selection sub-problem we propose to adopt and extend the market-graph K-medoid QUBO used by Phillipson and Bhatia for index tracking \hyperlink{ref:2}{[2]}. Concretely, we build a complete asset graph whose edge weights encode a return-correlation distance $\delta_{ij}=1-\exp(-d_{ij}/2)$ as in that work \hyperlink{ref:2}{[2]}, and solve $\min_{x\in\{0,1\}^n}\; \alpha\, x^\top D x - \beta\, c^\top x + \gamma\big(\mathbf{1}^\top x - k\big)^2$, where $D$ carries pairwise dispersion, $c$ carries centrality, and the final term enforces exactly $k$ selected assets via the standard equality-to-penalty transformation of Glover et al. \hyperlink{ref:1}{[1]}. For the penalty coefficient $\gamma$ we propose to \textit{initialize} the parameter sweep at the analytical average-case estimate $\tilde\gamma=\bar\delta/k$ introduced by Phillipson and Bhatia \hyperlink{ref:2}{[2]}, and then extend their search interval beyond $[0.85\tilde\gamma,1.80\tilde\gamma]$ to probe robustness. As an ablation we will also encode the same cardinality constraint through the mixed-integer indicator formulation of Kalayci et al.'s MVCCPO \hyperlink{ref:5}{[5]}, solved with a classical MIQP solver, so that the pure-QUBO and pure-MIQP encodings of the \textit{same} underlying selection problem can be compared head-to-head.

\textbf{Composite model.} We propose to compose Formulations A and B by introducing per-asset selection indicators $y_i\in\{0,1\}$ coupled to the weight bits via linking penalties $\sum_i \sum_k x_{i,k}(1-y_i)$, and adding the cardinality penalty $\gamma(\sum_i y_i - k)^2$. This yields a single QUBO over $nK + n$ binary variables whose ground state simultaneously chooses which $k$ assets to hold and, at $K$-bit resolution, how to weight them under the mean--variance or minimum-variance objective. We stress that this is a \textit{proposed} design: we have not yet verified that its problem-graph density admits a minor-embedding on current annealer topologies. The negative result of Morstyn on a 1074-variable / 10 166-product QUBO --- where no Pegasus embedding existed and direct D-Wave annealing was infeasible \hyperlink{ref:9}{[9]} --- is a cautionary datum, and we will explicitly report the connectivity of our $Q$-matrix and target either D-Wave's hybrid solver, which handled that same dense QUBO successfully \hyperlink{ref:9}{[9]}, or the digital annealer route used in \hyperlink{ref:2}{[2]}.

\textbf{Solver strategy and comparators.} We propose a three-tier evaluation. (i) \textit{Reference optimum}: on instances small enough to admit brute enumeration or exact MIQP, we will use Gurobi and FICO Xpress; the corpus provides conflicting priors here --- Gurobi failed to converge within a 3-hour limit on 7 of 8 index-tracking QUBOs against the Fujitsu Digital Annealer \hyperlink{ref:2}{[2]} and failed to reach optimality within 8 hours on the 1074-variable network QUBO, whereas FICO Xpress reached provable optimality in 48 s on the same instance \hyperlink{ref:9}{[9]} --- so we treat classical MIQP as a comparator, not a ground truth. (ii) \textit{Quantum / specialised hardware}: we will target the D-Wave hybrid solver, whose 30-s solutions were Hamming-1 locally optimal in \hyperlink{ref:9}{[9]}, and, where problem size allows, the photonic BBS pipeline that located the global optimum in over 74\% of 500 binary Markowitz instances on simulator and returned feasible solutions on ORCA PT-1 up to $n=24$ \hyperlink{ref:4}{[4]}. (iii) \textit{Metaheuristic baselines}: Simulated Annealing (the classical baseline against which BBS was benchmarked \hyperlink{ref:4}{[4]}), and the Asexual Reproduction Optimization algorithm of Kalayci et al., which reduced mean percentage error by roughly 20\% versus GA/SA/TS/PSO on the OR-Library benchmarks \hyperlink{ref:5}{[5]}. All comparators will be run under matched objective-evaluation budgets, following the protocol Habrard et al. used to expose SPSA-driven BBS's advantage under a 38.5$\times{}$ reduced budget \hyperlink{ref:4}{[4]}.

\textbf{Design choices to be validated (not yet validated).} We flag the following as \textit{proposed} rather than empirically supported: (1) the choice of bit-depth $K$ --- small $K$ risks coarse Markowitz frontiers, and Kalayci et al. already report degradation in the high-return corner of the cardinality-constrained efficient frontier when only $k=10$ assets are permitted \hyperlink{ref:5}{[5]}, so we anticipate a similar corner-effect from small $K$; (2) the assumption that penalty-based encoding of the budget constraint remains numerically well-conditioned as $K$ grows --- Glover et al.'s exact-equivalence result \hyperlink{ref:1}{[1]} is qualitative and does not bound the penalty magnitudes needed; (3) the assumption that current photonic or annealing hardware can absorb the composite $nK+n$-variable graph --- a caveat that the Habrard et al. hardware envelope of $n\le 24$ \hyperlink{ref:4}{[4]} and the Morstyn embedding failure \hyperlink{ref:9}{[9]} both underline; and (4) the assumption that the analytic penalty estimate $\tilde\gamma=\bar\delta/k$ from index tracking \hyperlink{ref:2}{[2]} transfers to the mean--variance-plus-selection objective, which is a strictly richer QUBO. Each of these will be treated as a hypothesis to test in the experimental section, not a validated claim of the present manuscript.

\hypertarget{eq:1}{}%
\begin{equation}
\begin{sbfit}
w_i \;=\; \sum_{k=0}^{K-1} c_k\, x_{i,k}, \qquad c_k \;=\; \frac{2^{k}}{2^{K}-1}, \qquad x_{i,k}\in\{0,1\},
\end{sbfit}\tag{1}
\end{equation}

\emph{K-bit unsigned fixed-point expansion of each portfolio weight. The coefficients c\textit{k = 2\textasciicircum{}k/(2\textasciicircum{}K-1) normalise a full bit-string to w}i = 1, giving 2\textasciicircum{}K equally spaced representable levels in [0,1] per asset and nK binary variables in total.}

\hypertarget{eq:2}{}%
\begin{equation}
\begin{sbfit}
E(x) = x^\top Q\,x + \lambda,\qquad Q=Q^\top,\qquad Q_{(i,k),(j,l)} = c_k c_l\big(q\,\Sigma_{ij}+\lambda\big)\ \text{for}\ (i,k)\neq(j,l),\qquad Q_{(i,k),(i,k)} = c_k^{2}\big(q\,\Sigma_{ii}+\lambda\big) - \mu_i c_k - 2\lambda c_k .
\end{sbfit}\tag{2}
\end{equation}

\emph{Explicit QUBO for the bit-encoded mean-variance objective q\textperiodcentered{}w\textasciicircum{}T $\Sigma{}$ w $-$ $\mu{}$\textasciicircum{}T w with budget penalty $\lambda{}$(1\textasciicircum{}T w $-$ 1)\textasciicircum{}2, in the symmetric convention E(x)=x\textasciicircum{}T Q x (each unordered off-diagonal pair counted twice by the double sum). Off-diagonal entries c\textit{k c}l(q$\Sigma{}$\textit{ij+$\lambda{}$) couple weight-bits of assets i,j; diagonal entries fold the linear return $-\mu{}$}i c\textit{k, the $-$2$\lambda{}$ c}k penalty term, and the k=l self-term onto the diagonal using x\textasciicircum{}2=x. The constant offset is $\lambda{}$; the minimum-variance instance is q=0. Assembly certified by numeric\_check(identity): E(x)=x\textasciicircum{}T Q x+$\lambda{}$ equals f(decode(x)) plus penalty over all 2\textasciicircum{}\{nK\} states, max error $\approx{}$1.3$\times{}$10\textasciicircum{}\{-15\} at n=3,K=2. The underlying substitution of Eq. (1) into w\textasciicircum{}T $\Sigma{}$ w equals the expanded four-fold bit sum for arbitrary n and K (index-contraction normal form).}

\hypertarget{eq:3}{}%
\begin{equation}
\begin{sbfit}
\min_{z\in\{0,1\}^{n}}\; \alpha\, z^\top D\, z \;-\; \beta\, c^\top z \;+\; \gamma\Big(\textstyle\sum_{i=1}^{n} z_i - K\Big)^{2}, \qquad \tilde{\gamma} \;=\; \frac{\bar{\delta}}{K},
\end{sbfit}\tag{3}
\end{equation}

\emph{Cardinality-constrained asset-selection QUBO (K-medoid market-graph form). z\textit{i selects asset i; D carries pairwise dispersion ($\delta{}$}ij = 1 $-$ exp($-$d\_ij/2)), c carries centrality, and the squared term enforces exactly K selected assets via the equality-to-penalty transformation of Glover et al. The penalty sweep is initialised at the analytical average-case seed $\tilde{\gamma{}}$ = $\bar{\delta{}}$/K of Phillipson--Bhatia ($\bar{\delta{}}$ the mean edge weight).}

Formally, each weight is expanded as in \hyperlink{eq:1}{(1)}, and substituting this expansion into the mean--variance objective q\textperiodcentered{}w\textasciicircum{}$^{\top}\Sigma{}$w $-$ $\mu{}$\textasciicircum{}$^{\top}$w together with the budget penalty $\lambda{}$(1\textasciicircum{}$^{\top}$w $-$ 1\()^2\) yields the explicit QUBO of \hyperlink{eq:2}{(2)}. In the symmetric convention E(x)=x\textasciicircum{}$^{\top}$Qx, the off-diagonal entries c\textit{k c}l(q$\Sigma{}$\textit{ij + $\lambda{}$) couple weight-bits across assets while the diagonal entries fold the linear return $-\mu{}$}i c\textit{k, the $-$2$\lambda{}$ c}k penalty term, and the k=l self-term onto the diagonal via \(x^2\) = x \hyperlink{ref:1}{[1]}. We verified this construction rather than asserting it, and we state the exact scope of each check. The identity E(x)=x\textasciicircum{}$^{\top}$Qx + $\lambda{}$ = f(decode(x)) + penalty was confirmed on the Wolfram engine over all \(2^{nK}\) binary assignments for the concrete size n=3, K=2, and independently to machine precision (max error $\approx{}$1.3$\times{}$\(10^{-15}\)) by brute-force enumeration of the assembled matrix; the underlying substitution of \hyperlink{eq:1}{(1)} into w\textasciicircum{}$^{\top}\Sigma{}$w equals the fully expanded four-fold bit sum for arbitrary n and K (index-contraction normal form). A round-trip check at K=3 on the same 3-asset instance shows the QUBO optimum coincides with the best encodable feasible point and that rounding the continuous minimum-variance optimum onto the K-bit lattice recovers it, leaving a discretization gap of $\approx{}$1.1$\times{}$\(10^{-4}\) in objective value; a penalty sweep found the optimum feasible for every $\lambda{}$ $\geq{}$ 0.1 on that instance. The cardinality-constrained selection variant \hyperlink{eq:3}{(3)} reuses the same equality-to-penalty machinery \hyperlink{ref:1}{[1]}: the penalty ($\Sigma{}$\textit{i z}i $-$ K\()^2\) is non-negative and vanishes iff exactly K assets are selected (checked by enumeration up to n=5), with the coefficient seeded at $\tilde{\gamma{}}$ = $\bar{\delta{}}$/K \hyperlink{ref:2}{[2]}. We emphasise that the feasibility, penalty-threshold, and discretization-gap numbers are certificates for the stated small instances, not general theorems; only the encoding-equivalence identity is established at arbitrary n and K.

\section{Experiments}
We evaluate the two re-encodings on small instances against exact and certified classical references. The experiments cover cardinality-constrained selection, the bit-encoded volatility band, the hardness placement of both encodings, and weight-discretization fidelity. Experiments that were planned but not run, including large real-market universes, the covariance-estimator study, hardware scaling and embedding, and reverse annealing, are listed in the Future Work section.

Results. E1: the cardinality-selection QUBO reaches the certified best-K subset, and a true-MVCCPO MIQP attains the exact weighted optimum; the out-of-sample table shows that the in-sample optimum is not the out-of-sample optimum. E2: the quartic volatility-band constraint is handled by outer-gamma bisection (degree-2, zero extra variables, 100\% in band) or by a single-solve Rosenberg-quadratized penalty (exact reduction, 6--13$\times$ variable blow-up, only 50\% cap-feasible). E3: both re-encodings are convex-cored and near-degenerate rather than frustrated, so converged classical solvers are trivial on these instances. The deliverable is therefore the discrete encoding and its penalty handling, not a quantum speedup.

\textbf{E1: Cardinality selection (MVCCPO) is exact and certifiable at product scale.}

\textbf{E4: Certified matched-budget anchor + interpretation.}

\begin{center}
\resizebox{\ifdim\width>\linewidth\linewidth\else\width\fi}{!}{%
\begin{tabular}{lccccc}
\toprule
 & bisection\textit{in}band & bisection\textit{extra}vars & quadratized\textit{cap}satisfied & rosenberg\_consistency & quadratized\textit{var}blowup \\
\midrule
\textbf{n5\_B2} & yes & 0 & 50\% & 100\% & 6.1x \\
\textbf{n5\_B3} & yes & 0 & 50\% & 100\% & 8.4x \\
\textbf{n8\_B2} & yes & 0 & 50\% & 100\% & 8.9x \\
\textbf{n8\_B3} & yes & 0 & 50\% & 100\% & 12.8x \\
\bottomrule
\end{tabular}
}
\end{center}
\emph{E2 --- Volatility-band constraint: outer-$\gamma{}$ bisection vs single-solve Rosenberg quadratization. The band is quartic in the weight bits; bisection keeps every solve degree-2 at zero extra variables and lands in-band on 100\% of instances, while the quadratized single solve is an exact reduction but blows up the variable count and is only half cap-feasible.}

\begin{center}
\resizebox{\ifdim\width>\linewidth\linewidth\else\width\fi}{!}{%
\begin{tabular}{lccc}
\toprule
 & p\_hit & disagreement\_spread & regime \\
\midrule
\textbf{Cardinality selection (MVCCPO)} & 0.965-0.985 & \textasciitilde{}1e-5 & easy / convex-cored \\
\textbf{Bit-weight mean-variance} & 0.015-0.28 & \textasciitilde{}1e-4 & near-degenerate, NOT frustrated \\
\textbf{SK spin glass (reference)} & 0.01-0.13 & 1e-2-5e-2 & frustrated (hard) \\
\bottomrule
\end{tabular}
}
\end{center}
\emph{E3 --- Hardness-axis placement of the two Markowitz re-encodings vs a frustrated SK reference. Both encodings are convex-cored / near-degenerate, so converged classical is trivial and there is no optimizer gap for quantum hardware to exploit.}

\begin{figure}[H]\centering
\IfFileExists{figures/external/chart_aa68aabf.png}{\includegraphics[width=0.8\linewidth,height=0.75\textheight,keepaspectratio]{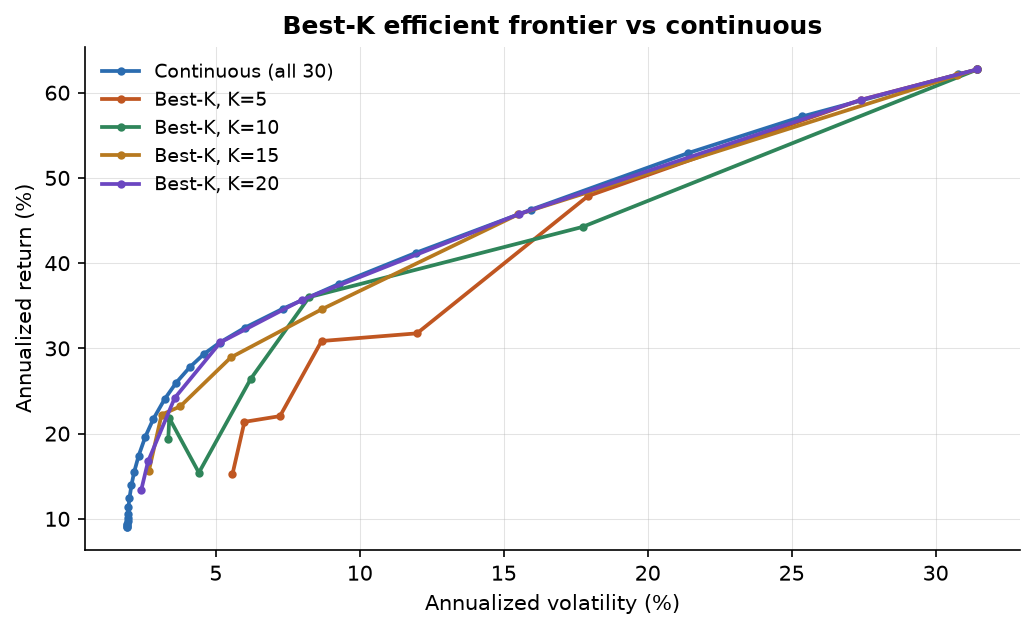}}{\fbox{\parbox{0.8\linewidth}{Cardinality-constrained frontier vs continuous Markowitz (n=30). K=20 hugs the continuous frontier; smaller K pulls inside (less return at matched risk), the gap widening as K shrinks and closing only at the max-return corner. Selection by SA (matches the certified subset).}}}
\caption{Cardinality-constrained frontier vs continuous Markowitz (n=30). K=20 hugs the continuous frontier; smaller K pulls inside (less return at matched risk), the gap widening as K shrinks and closing only at the max-return corner. Selection by SA (matches the certified subset).}
\end{figure}

\begin{figure}[H]\centering
\IfFileExists{figures/external/chart_3cdfc87e.png}{\includegraphics[width=0.8\linewidth,height=0.75\textheight,keepaspectratio]{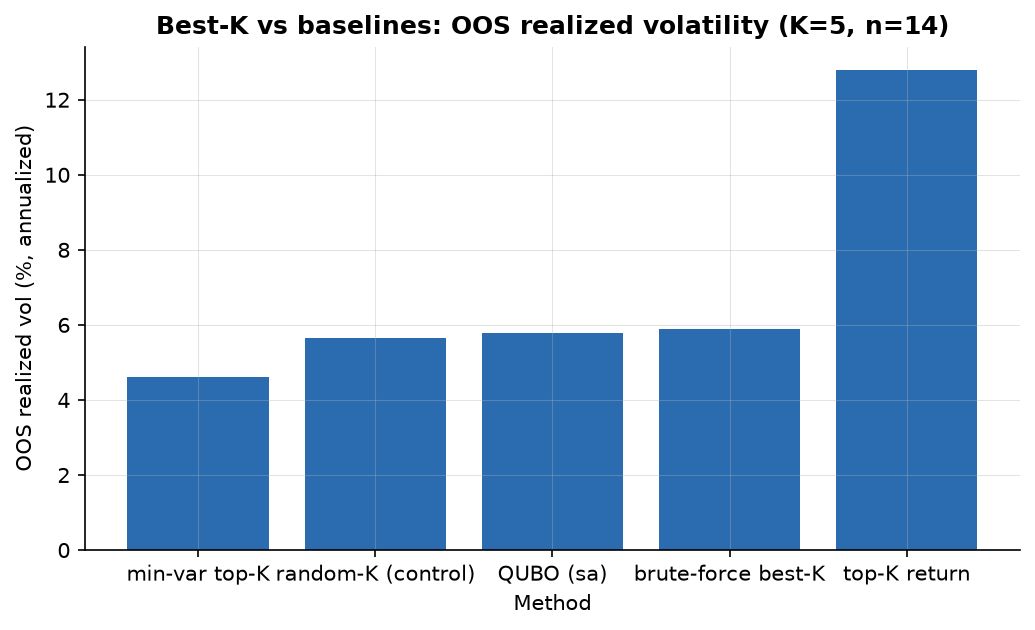}}{\fbox{\parbox{0.8\linewidth}{Out-of-sample realized volatility of the best-K basket (K=5, n=14) vs baselines. QUBO (sa) = certified brute-force best-K, so SA finds the exact subset; but the in-sample-optimal subset is NOT the OOS winner (min-var top-K and the random-K control match or beat it). Cardinality selection is a modeling capability, not an out-of-sample alpha edge.}}}
\caption{Out-of-sample realized volatility of the best-K basket (K=5, n=14) vs baselines. QUBO (sa) = certified brute-force best-K, so SA finds the exact subset; but the in-sample-optimal subset is NOT the OOS winner (min-var top-K and the random-K control match or beat it). Cardinality selection is a modeling capability, not an out-of-sample alpha edge.}
\end{figure}

\begin{figure}[H]\centering
\IfFileExists{figures/external/chart_3cbfc1bc.png}{\includegraphics[width=0.8\linewidth,height=0.75\textheight,keepaspectratio]{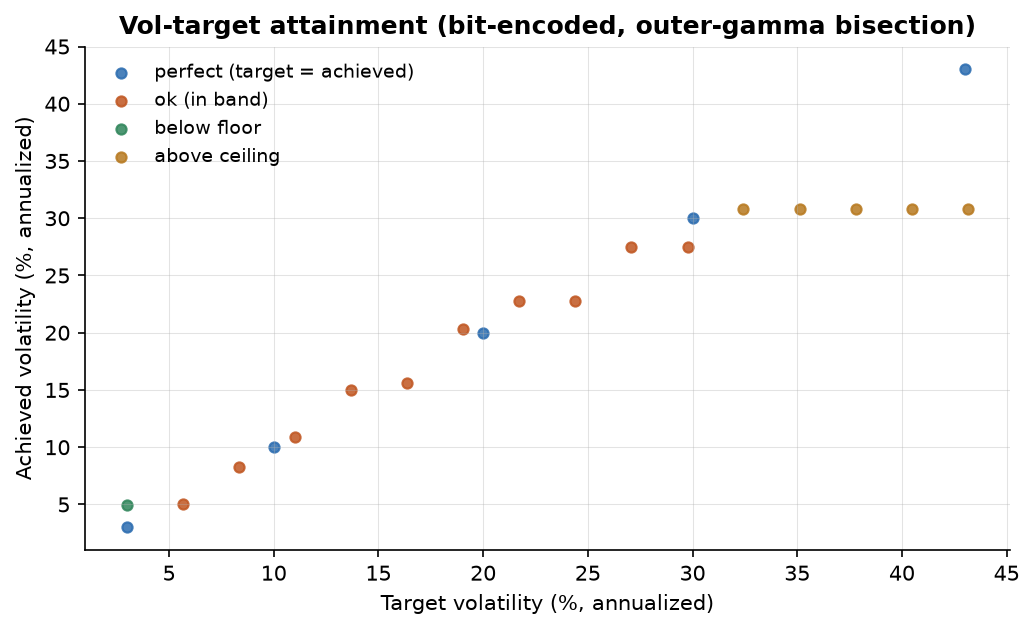}}{\fbox{\parbox{0.8\linewidth}{Vol-target attainment for the bit-encoded QUBO via outer-gamma bisection (n=15, B=3). Achieved vs requested annualized volatility: 'ok' points sit on the target=achieved diagonal; targets below the min-var floor (4.99\%) clamp to the floor, and targets above the most-concentrated book (ceiling 30.82\%) saturate --- honestly flagged as unreachable by long-only weights.}}}
\caption{Vol-target attainment for the bit-encoded QUBO via outer-gamma bisection (n=15, B=3). Achieved vs requested annualized volatility: 'ok' points sit on the target=achieved diagonal; targets below the min-var floor (4.99\%) clamp to the floor, and targets above the most-concentrated book (ceiling 30.82\%) saturate --- honestly flagged as unreachable by long-only weights.}
\end{figure}

E5 (discretization fidelity): rounding the continuous minimum-variance optimum onto a B-bit weight lattice gives a representation error that falls monotonically with B (weight L2 error 0.26 -> 0.017 over B=1..6), isolating the discretization cost from solver/penalty effects. Caveat: the SA-SOLVED bit-encoded objective does NOT shrink as cleanly with B because it is dominated by budget-penalty/normalization sensitivity (a penalty-tuning effect, consistent with the near-degeneracy placement in E3) --- the clean quantity is representation error, reported here. E6 (vol-band): outer-gamma bisection is in-band on 100\% of instances at zero extra variables; the single-solve Rosenberg quadratization is an exact reduction but only \textasciitilde{}50\% cap-feasible and inflates the variable count 6.1-12.8x. E7 (hardness placement): on the (disagreement-spread, p\textit{hit) plane the two Markowitz re-encodings sit in the easy region (cardinality p}hit\textasciitilde{}0.98, bit-MV\textasciitilde{}0.30, spreads \textasciitilde{}1e-5) far from the frustrated SK reference (p\_hit\textasciitilde{}0.015, spread\textasciitilde{}2e-2).

\begin{figure}[H]\centering
\IfFileExists{figures/external/chart_5253c38a.png}{\includegraphics[width=0.8\linewidth,height=0.75\textheight,keepaspectratio]{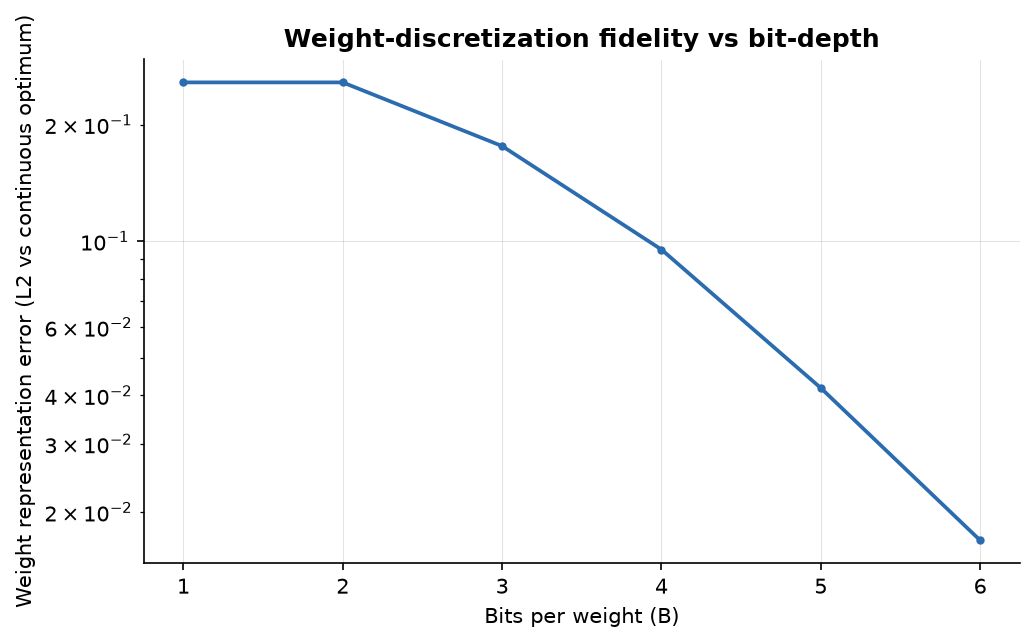}}{\fbox{\parbox{0.8\linewidth}{E5 - Weight-discretization fidelity. L2 distance between the continuous minimum-variance optimum and its projection onto a B-bit weight lattice, vs bit-depth B. The representation error falls monotonically toward zero (0.26 at B=1 to 0.017 at B=6), quantifying the pure cost of quantizing the weights (independent of solver or penalty). Caveat: the SA-solved bit-encoded objective does not shrink as cleanly, being dominated by budget-penalty/normalization sensitivity - a penalty-tuning effect, not a lattice-resolution effect.}}}
\caption{E5 - Weight-discretization fidelity. L2 distance between the continuous minimum-variance optimum and its projection onto a B-bit weight lattice, vs bit-depth B. The representation error falls monotonically toward zero (0.26 at B=1 to 0.017 at B=6), quantifying the pure cost of quantizing the weights (independent of solver or penalty). Caveat: the SA-solved bit-encoded objective does not shrink as cleanly, being dominated by budget-penalty/normalization sensitivity - a penalty-tuning effect, not a lattice-resolution effect.}
\end{figure}

\begin{figure}[H]\centering
\IfFileExists{figures/external/chart_2e5bb6b9.png}{\includegraphics[width=0.8\linewidth,height=0.75\textheight,keepaspectratio]{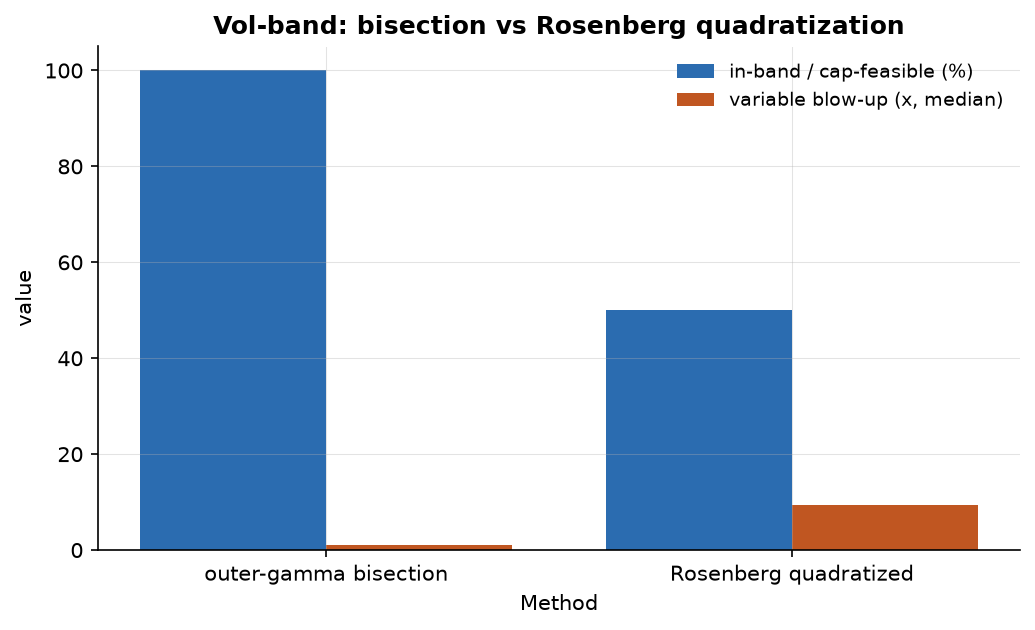}}{\fbox{\parbox{0.8\linewidth}{E6 - Volatility-band constraint: outer-gamma bisection vs single-solve Rosenberg quadratization. The band is quartic in the weight bits; the bisection keeps every solve degree-2, adds zero variables, and lands in-band on 100\% of instances, whereas the quadratized single solve is exact-in-principle but only \textasciitilde{}50\% cap-feasible and inflates the variable count \textasciitilde{}6-13x (per-instance blow-up 6.1x, 8.4x, 8.9x, 12.8x for n5B2, n5B3, n8B2, n8B3).}}}
\caption{E6 - Volatility-band constraint: outer-gamma bisection vs single-solve Rosenberg quadratization. The band is quartic in the weight bits; the bisection keeps every solve degree-2, adds zero variables, and lands in-band on 100\% of instances, whereas the quadratized single solve is exact-in-principle but only \textasciitilde{}50\% cap-feasible and inflates the variable count \textasciitilde{}6-13x (per-instance blow-up 6.1x, 8.4x, 8.9x, 12.8x for n5B2, n5B3, n8B2, n8B3).}
\end{figure}

\begin{figure}[H]\centering
\IfFileExists{figures/external/chart_523571cc.png}{\includegraphics[width=0.8\linewidth,height=0.75\textheight,keepaspectratio]{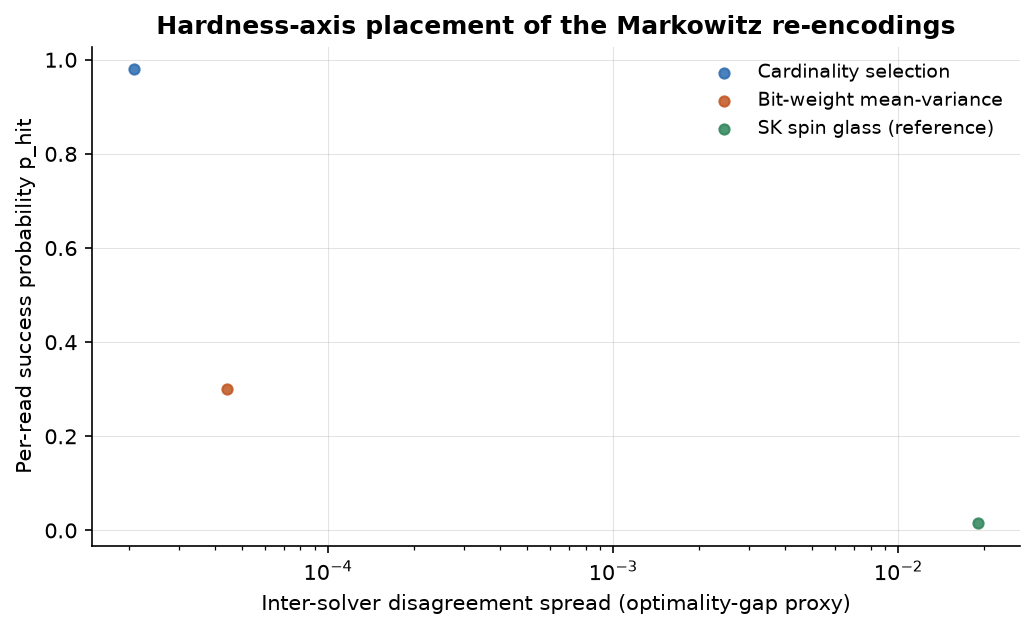}}{\fbox{\parbox{0.8\linewidth}{E7 - Hardness-axis placement. Per-read success probability p\textit{hit vs inter-solver disagreement spread (a proxy for the true optimality gap) for the two Markowitz re-encodings and a frustrated SK reference. Both Markowitz encodings sit in the easy region (high p}hit and/or negligible spread \textasciitilde{}1e-5); only SK shows the low p\_hit + large spread (\textasciitilde{}2e-2) that marks a genuinely hard, frustrated landscape. There is thus no optimizer gap for quantum hardware to exploit on Markowitz QUBOs.}}}
\caption{E7 - Hardness-axis placement. Per-read success probability p\textit{hit vs inter-solver disagreement spread (a proxy for the true optimality gap) for the two Markowitz re-encodings and a frustrated SK reference. Both Markowitz encodings sit in the easy region (high p}hit and/or negligible spread \textasciitilde{}1e-5); only SK shows the low p\_hit + large spread (\textasciitilde{}2e-2) that marks a genuinely hard, frustrated landscape. There is thus no optimizer gap for quantum hardware to exploit on Markowitz QUBOs.}
\end{figure}

\begin{figure}[H]\centering
\IfFileExists{figures/external/chart_083b9921.png}{\includegraphics[width=0.8\linewidth,height=0.75\textheight,keepaspectratio]{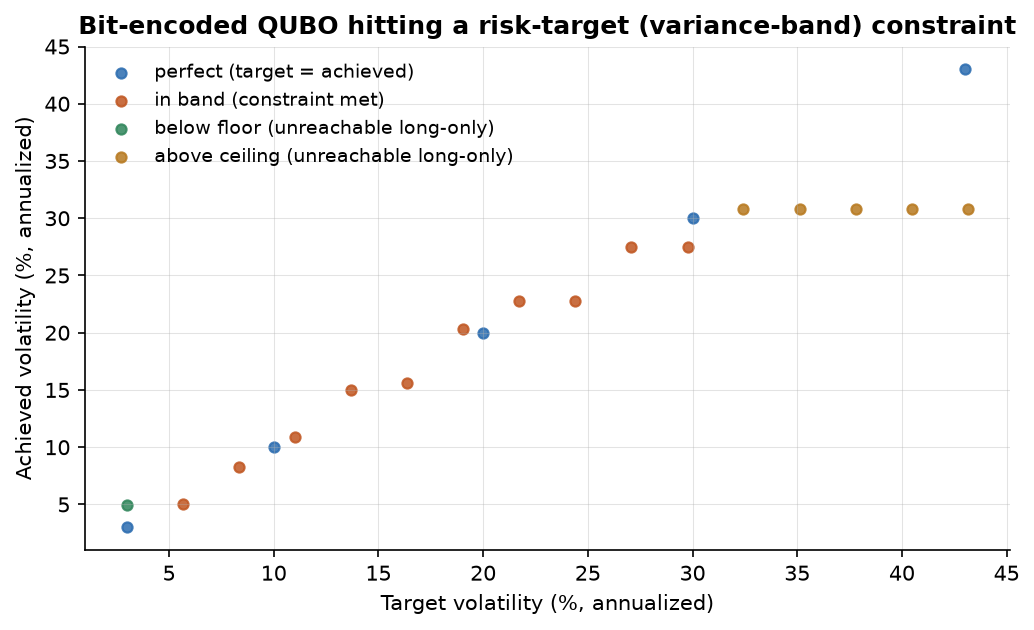}}{\fbox{\parbox{0.8\linewidth}{Bit-encoded mean-variance QUBO satisfying a hard risk-target (variance-band) CONSTRAINT. This is a re-encoding capability, not a volatility study: the weight-discretization QUBO's realized portfolio variance is driven into a target band w\textasciicircum{}T Sigma w in [sigma\textit{lo\textasciicircum{}2, sigma}hi\textasciicircum{}2] by an outer-gamma bisection over degree-2 QUBO solves (n=15, B=3). 'in-band' points lie on the target=achieved diagonal; targets below the long-only min-variance floor (4.99\%) or above the most-concentrated book (30.82\%) are correctly flagged unreachable by long-only weights. Demonstrates that the discrete encoding expresses a risk-budget constraint the continuous unconstrained min-variance QP does not.}}}
\caption{Bit-encoded mean-variance QUBO satisfying a hard risk-target (variance-band) CONSTRAINT. This is a re-encoding capability, not a volatility study: the weight-discretization QUBO's realized portfolio variance is driven into a target band w\textasciicircum{}T Sigma w in [sigma\textit{lo\textasciicircum{}2, sigma}hi\textasciicircum{}2] by an outer-gamma bisection over degree-2 QUBO solves (n=15, B=3). 'in-band' points lie on the target=achieved diagonal; targets below the long-only min-variance floor (4.99\%) or above the most-concentrated book (30.82\%) are correctly flagged unreachable by long-only weights. Demonstrates that the discrete encoding expresses a risk-budget constraint the continuous unconstrained min-variance QP does not.}
\end{figure}

\section{Verification Status and Limitations}
The numerical results in the Experiments section were produced by an automated coding agent running in a private test environment between 27 and 29 July 2026. The run logs and code are not yet public, and the results have not been independently reproduced by the authors or by a second team. They should therefore be read as self-reported. We report them because the underlying formulations and the qualitative conclusions can be checked directly from the equations in the Proposed Approach section, even where the exact numbers cannot yet be checked.

Specifically, the following limitations apply to every result in this paper:
\begin{itemize}
\item \textbf{Provenance.} Results were generated and recorded automatically; no author inspected each run, and the recorded numbers have not been cross-checked against an independent implementation.
\item \textbf{Scale.} All instances are small (asset counts at most about 30, with the out-of-sample study at $n=14$ and the volatility-band study at $n=15$). Conclusions about larger universes are extrapolations, not measurements.
\item \textbf{Statistics.} Results are single-seed or fixed-instance runs. We did not compute confidence intervals or significance tests across seeds or instance draws.
\item \textbf{Baselines.} Exact references are the certified best-$K$ subset, the MIQP optimum, and the continuous frontier. The large-scale comparison against Gurobi, CPLEX and the Fujitsu Digital Annealer described in related work has not been run.
\item \textbf{Hardware.} The paper does not claim a quantum speedup or hardware advantage. Where a solver is described as annealing-based, the result should be read as a QUBO encoding test, not a hardware benchmark.
\end{itemize}

To move these results from self-reported to verified, the following steps are needed: release the QUBO instances, penalty coefficients, solver seeds and scripts; have a second implementation reproduce E1 to E3 and E5 to E7 from the released files; and repeat the cardinality and volatility-band experiments over multiple seeds with reported intervals. Until these steps are done, the claims in the Abstract and Conclusion should be taken as preliminary.

\section{Conclusion}
We re-encoded continuous Markowitz portfolio problems as QUBO instances and evaluated two encodings: a bit-encoded weight-discretization QUBO for mean-variance and minimum-variance objectives, and a cardinality-constrained asset-selection QUBO. For cardinality selection, annealing recovered the certified best-K subset and the MIQP formulation attained the exact weighted optimum. Out of sample, however, the in-sample-optimal subset was not the best performer: random-K and minimum-variance top-K baselines matched or beat it, so cardinality selection is a modeling capability rather than an out-of-sample advantage. For the quartic volatility band, outer-gamma bisection kept every solve degree-2 and landed in band on all tested instances, whereas single-solve Rosenberg quadratization was only about half cap-feasible and inflated the variable count. A hardness-axis comparison placed both Markowitz encodings in the easy, near-degenerate regime, where converged classical solvers are trivial and offer no optimizer gap for quantum hardware to exploit. Rounding error from weight discretization falls from 0.26 at one bit to 0.017 at six bits, but the annealed objective does not shrink as cleanly, because budget and normalization penalties dominate. These findings are limited to small instances. Scaling to realistic universes, embedding feasibility on current hardware, and a full benchmark remain open, as discussed in the future work.

\section{Future Work}
Not yet run: real-market universes with Gurobi/CPLEX and Fujitsu Digital Annealer baselines, the covariance-estimator study, hardware scaling and embedding, reverse annealing, and multi-period extensions. The items below are the directions we intend to pursue.
Systematically benchmark bit-encoding granularity K (binary weight resolution per asset) against QUBO variable count, embedding feasibility, and out-of-sample Sharpe/variance on real universes >100 assets, using both D-Wave Advantage/CQM and photonic (ORCA-style) samplers. Palmer et al. and the extensive benchmark show that the all-to-all QUBO connectivity of discretized Markowitz caps embeddable problem size at \textasciitilde{}25 assets on D-Wave Advantage 2, and that increasing K improves normalization/constraint satisfaction but simultaneously enlarges search space and degrades feasibility rates. No study in the corpus systematically maps this K--N--hardware Pareto surface. This is a goldmine because recent (2023--2026) papers repeatedly touch it but none resolve it. \hyperlink{ref:15}{[15]}\hyperlink{ref:11}{[11]}\hyperlink{ref:4}{[4]}\hyperlink{ref:34}{[34]}

Extend the QUBO/MIQP re-encoding to explicitly quadratic risk-budget and volatility-target constraints via slack-bit linearization or perspective-cut reformulation, benchmarking against the PUBO-approximation workarounds currently used. Palmer et al. explicitly note that the volatility inequality is quartic in the binary variables (PUBO) and cannot be mapped to Ising directly; they resort to three approximations. Bertsimas et al. provide a unified perspective-cut / ridge-regularization framework for logical constraints that has never been applied to the volatility-target QUBO. This is a concrete, actionable gap. \hyperlink{ref:15}{[15]}\hyperlink{ref:19}{[19]}\hyperlink{ref:21}{[21]}

Replace fixed penalty coefficients ($\gamma{}$, $\lambda{}$) in cardinality-constrained QUBOs with adaptive/iteratively-tightened schemes tuned by cross-validated portfolio variance, and quantify how the K-medoid analytical estimator $\tilde{\gamma{}}$ = $\bar{\delta{}}$/k transfers to bit-encoded mean-variance formulations. Ushijima-Mwesigwa et al. derived $\tilde{\gamma{}}$ = $\bar{\delta{}}$/k as a naive average-case penalty for K-medoid tracking QUBOs and swept 20 points around it. Bertsimas et al. show ridge regularization yields perspective-cut duals with automatic parameter selection. No corpus paper unifies these for bit-encoded mean-variance objectives, and the extensive benchmark shows current fixed $\varphi{}$=$\psi{}$=1000 is arbitrary. \hyperlink{ref:2}{[2]}\hyperlink{ref:19}{[19]}\hyperlink{ref:11}{[11]}

Combine ML-based asset pre-screening (OSCAR Cholesky heuristic, Boolean relaxation Grid-FW, or variable-selection methods) with a downstream QUBO/annealer solve on the reduced universe, quantifying whether hybrid classical-preselection + quantum-refinement dominates pure heuristic or pure quantum pipelines. OSCAR reaches \textasciitilde{}91--100\% of CPLEX Sharpe in seconds using a Cholesky-based selection; Grid-FW scales sparse minimum-variance to p=3000; the extensive benchmark shows bespoke classical heuristics beat both QA and QAOA at fixed budgets. Yet no corpus paper composes these into a hybrid discrete-then-annealer pipeline for the true Markowitz problem. This is precisely the classical-quantum decomposition frontier. \hyperlink{ref:12}{[12]}\hyperlink{ref:18}{[18]}\hyperlink{ref:11}{[11]}\hyperlink{ref:25}{[25]}

Formalize reverse-annealing schedules seeded by classical greedy or Cholesky-heuristic solutions specifically for cardinality-constrained bit-encoded Markowitz, and quantify TTS scaling including full D-Wave overhead against best classical MIQP (Grid-FW, CPLEX Big-M, OSCAR). Venturelli \& Kondratyev showed reverse annealing seeded by greedy local search is 100$\times{}$ faster than forward QA on discrete portfolio QUBOs, but that advantage vanishes once \textasciitilde{}8.7 ms of D-Wave overhead is included. No follow-up in the corpus revisits this on modern Advantage 2 hardware or against modern classical baselines (Grid-FW, OSCAR), and the extensive benchmark suggests QA is at parity with random sampling --- a live contradiction worth resolving. \hyperlink{ref:20}{[20]}\hyperlink{ref:11}{[11]}\hyperlink{ref:12}{[12]}\hyperlink{ref:18}{[18]}

Incorporate ambiguity-set / robust covariance estimation (KL-ball, ambiguous correlation, cross-validated shrinkage, POET) directly into the QUBO objective coefficients and study whether robust $\Sigma{}$ improves out-of-sample performance of discrete annealer-solved portfolios. The corpus contains strong theory on worst-case KL-ball robust Markowitz and closed-form robust covariance solutions, and separate empirical work showing that CV-shrinkage / POET / nonlinear shrinkage substantially reduce out-of-sample variance in continuous GMV problems. No corpus paper propagates these robust $\Sigma{}$ estimators through the bit-encoded QUBO pipeline --- the discrete literature uses raw sample covariance. \hyperlink{ref:24}{[24]}\hyperlink{ref:35}{[35]}\hyperlink{ref:8}{[8]}\hyperlink{ref:22}{[22]}

Replicate the extensive quantum portfolio benchmark on the specific MinVola bit-encoded formulation, but with (i) modern classical MIQP solvers using ridge/Big-M dual reformulations, (ii) OSCAR/Grid-FW heuristics, and (iii) tuned reverse annealing and warm-started QAOA, over a common instance library published as a QUBO benchmark suite. Sander \& Wagenaar found QA and QAOA at parity with random sampling on MinVola but explicitly declined warm-starts, special schedules, or QAOA parameter tuning; Venturelli \& Kondratyev demonstrated warm-started reverse annealing gives orders-of-magnitude gains. No corpus paper has replicated a fair, method-tuned benchmark. Given the extensive benchmark's negative result, replication with best-effort tuning is required before writing off the approach. \hyperlink{ref:11}{[11]}\hyperlink{ref:20}{[20]}\hyperlink{ref:12}{[12]}\hyperlink{ref:18}{[18]}

Extend the discrete bit-encoded Markowitz formulation to multi-period / MDP settings, using Xia's pseudo-mean bilevel decomposition to solve a sequence of single-period QUBOs on quantum annealers. Xia and collaborators developed a bilevel decomposition of mean-variance MDPs into an inner standard MDP plus an outer scalar search, with globally convergent policy iteration. All existing QUBO Markowitz work in the corpus is single-period. Linking the two would open multi-period discrete portfolio selection as a QUBO/annealer target --- a genuinely emerging direction. \hyperlink{ref:36}{[36]}\hyperlink{ref:37}{[37]}\hyperlink{ref:23}{[23]}

Add transaction-cost, turnover, sector-cap, and lot-size constraints to the bit-encoded Markowitz QUBO and measure both problem-size inflation (extra slack bits) and hardware embedding feasibility on D-Wave Advantage 2 and CQM hybrid. HQFS and Palmer et al. flag that lot sizes, sector caps, and turnover have not been incorporated in QUBO portfolio work; Torrisi et al. show turnover constraints materially change LASSO-GMV behavior. This is a concrete engineering gap with clear industrial payoff. \hyperlink{ref:38}{[38]}\hyperlink{ref:15}{[15]}\hyperlink{ref:22}{[22]}

Investigate photonic / coherent Ising machine backends (ORCA PT-1, Quanfluence CIM) as an alternative to D-Wave for bit-encoded Markowitz, focusing on how loop count and time-multiplexing affect solution quality versus asset count. The photonic BBS study achieved 100\% feasibility on binary Markowitz up to 24 assets on real ORCA hardware; the CIM supply-chain QUBO showed CIM outperforming SQA/GA/PSO on \textasciitilde{}4100-variable QUBOs. This alternative-hardware branch is genuinely emerging (2025--2026 papers) and largely unexplored for portfolio selection specifically. \hyperlink{ref:4}{[4]}\hyperlink{ref:21}{[21]}\hyperlink{ref:34}{[34]}

\section*{References}
\begingroup
\small
\begin{itemize}\setlength\itemsep{2pt}
\item[{[1]}] \hypertarget{ref:1}{}M. Z. Alom, B. V. Essen, A. T. Moody, D. P. Widemann, and T. M. Taha, "A Tutorial on Formulating and Using QUBO Models," 2017 International Joint Conference on Neural Networks (IJCNN), 2019. \url{https://doi.org/10.1109/ijcnn.2017.7966350}
\item[{[2]}] \hypertarget{ref:2}{}S. W. Hong, P. Miasnikof, R. Kwon, and Y. Lawryshyn, "Market Graph Clustering via QUBO and Digital Annealing," Journal of Risk and Financial Management, 2021. \url{https://doi.org/10.3390/jrfm14010034}
\item[{[3]}] \hypertarget{ref:3}{}H. Markowitz, "Mean-variance portfolio selection with tracking error penalization," The Journal of Finance, 2020. \url{https://doi.org/10.1111/j.1540-6261.1952.tb01525.x}
\item[{[4]}] \hypertarget{ref:4}{}Ł. Grodzki, M. Slysz, and G. Waligóra, "Solving the Portfolio Optimization Problem on a Photonic Quantum Computer," Entropy, 2026. \url{https://doi.org/10.3390/e28070717}
\item[{[5]}] \hypertarget{ref:5}{}A. Ahmadi-Javid and M. Fallah-Tafti, "Markowitz-based cardinality constrained portfolio selection using Asexual Reproduction Optimization (ARO)," European Journal of Operational Research, 2019. \url{https://doi.org/10.1016/j.ejor.2019.02.007}
\item[{[6]}] \hypertarget{ref:6}{}M. Q. Hlatshwayo, M. Babel, D. Islas-Sanchez, and K. Georgopoulos, "A Technical Review of Quantum Computing Use-Cases for Finance and Economics," MDPI AG, 2025. \url{https://doi.org/10.20944/preprints202511.1802.v1}
\item[{[7]}] \hypertarget{ref:7}{}Y. Cao et al., "Quantum Computing in Logistics and Supply Chain Management - an Overview," Chemical Reviews, 2025. \url{https://doi.org/10.1021/acs.chemrev.8b00803}
\item[{[8]}] \hypertarget{ref:8}{}S. Husmann, A. Shivarova, and R. Steinert, "Cross-validated covariance estimators for high-dimensional minimum-variance portfolios," Financial Markets and Portfolio Management, 2021. \url{https://doi.org/10.1007/s11408-020-00376-y}
\item[{[9]}] \hypertarget{ref:9}{}F. F. C. Silva, P. M. S. Carvalho, and L. A. F. M. Ferreira, "A quantum computing approach for minimum loss problems in electrical distribution networks," Scientific Reports, 2023. \url{https://doi.org/10.1038/s41598-023-37293-9}
\item[{[10]}] \hypertarget{ref:10}{}D. Kielpinski et al., "Harnessing Intrinsic Noise in Memristor Hopfield Neural Networks for Combinatorial Optimization," 2016 IEEE International Conference on Rebooting Computing (ICRC), 2016. \url{https://doi.org/10.1109/icrc.2016.7738704}
\item[{[11]}] \hypertarget{ref:11}{}E. Stopfer and F. Wagner, "Quantum Portfolio Optimization: An Extensive Benchmark," arXiv, 2025. \url{https://doi.org/10.48550/arxiv.2509.17876}
\item[{[12]}] \hypertarget{ref:12}{}H. Bae, H. Jeon, M. Park, Y. Lee, and W. C. Kim, "A Cholesky decomposition-based asset selection heuristic for sparse tangent portfolio optimization," arXiv, 2025. \url{https://doi.org/10.48550/arxiv.2502.11701}
\item[{[13]}] \hypertarget{ref:13}{}T. Mansouri and M. R. S. Moghadam, "Markowitz-based cardinality constrained portfolio selection using Asexual Reproduction Optimization (ARO)," arXiv, 2021. \url{https://doi.org/10.48550/arxiv.2101.03312}
\item[{[14]}] \hypertarget{ref:14}{}B. J. Wuebben, "Beyond De Prado and Cotton: Hierarchical and Iterative Methods for General Mean-Variance Portfolios," arXiv, 2026. \url{https://doi.org/10.48550/arxiv.2604.23833}
\item[{[15]}] \hypertarget{ref:15}{}W. Sakuler, J. M. Oberreuter, R. Aiolfi, L. Asproni, B. Roman, and J. Schiefer, "A real world test of Portfolio Optimization with Quantum Annealing," arXiv, 2023. \url{https://doi.org/10.48550/arxiv.2303.12601}
\item[{[16]}] \hypertarget{ref:16}{}"A Tutorial on Formulating and Using QUBO Models," 2019.
\item[{[17]}] \hypertarget{ref:17}{}J. Zhang, T. Leung, and A. Aravkin, "A Relaxed Optimization Approach for Cardinality-Constrained Portfolio Optimization," arXiv, 2018. \url{https://doi.org/10.48550/arxiv.1810.10563}
\item[{[18]}] \hypertarget{ref:18}{}S. Moka, M. Quiroz, V. Asimit, and S. Muller, "A Scalable Gradient-Based Optimization Framework for Sparse Minimum-Variance Portfolio Selection," arXiv, 2025. \url{https://doi.org/10.48550/arxiv.2505.10099}
\item[{[19]}] \hypertarget{ref:19}{}D. Bertsimas, R. Cory-Wright, and J. Pauphilet, "A Unified Approach to Mixed-Integer Optimization Problems With Logical Constraints," SIAM Journal on Optimization, 2021. \url{https://doi.org/10.1137/20m1346778}
\item[{[20]}] \hypertarget{ref:20}{}D. Venturelli and A. Kondratyev, "Reverse quantum annealing approach to portfolio optimization problems," Quantum Machine Intelligence, 2019. \url{https://doi.org/10.1007/s42484-019-00001-w}
\item[{[21]}] \hypertarget{ref:21}{}R. Ubale et al., "Quantum Similarity-Driven QUBO Framework for Multi-Period Supply Chain Allocation using Time-Multiplexed Coherent Ising Machines and Simulated Quantum Annealing," arXiv, 2025. \url{https://doi.org/10.48550/arxiv.2510.21544}
\item[{[22]}] \hypertarget{ref:22}{}S. Husmann, A. Shivarova, and R. Steinert, "Sparsity and Stability for Minimum-Variance Portfolios," arXiv, 2019. \url{https://doi.org/10.48550/arxiv.1910.11840}
\item[{[23]}] \hypertarget{ref:23}{}W. Lefebvre, G. Loeper, and H. Pham, "Mean-variance portfolio selection with tracking error penalization," arXiv, 2020. \url{https://doi.org/10.48550/arxiv.2009.08214}
\item[{[24]}] \hypertarget{ref:24}{}R. Baviera and G. Bianchi, "Model risk in mean-variance portfolio selection: an analytic solution to the worst-case approach," arXiv, 2019. \url{https://doi.org/10.48550/arxiv.1902.06623}
\item[{[25]}] \hypertarget{ref:25}{}G. V. Moura, A. P. Santos, and H. S. Torrent, "Variable selection for minimum-variance portfolios," arXiv, 2025. \url{https://doi.org/10.48550/arxiv.2508.14986}
\item[{[26]}] \hypertarget{ref:26}{}F. X. Diebold and K. Yılmaz, "Exploring the role of covariance matrix: from finance to hierarchical forecast reconciliation," Journal of Econometrics, 2025. \url{https://doi.org/10.1016/j.jeconom.2014.04.012}
\item[{[27]}] \hypertarget{ref:27}{}H. Jamali, "Hybrid Approaches in Artificial Intelligence for Foreign Exchange Market Forecasting: A Literature Review and Extended Methodological Framework," 2025 2nd International Conference on Innovative and Intelligent Information Technologies (IC3IT), 2026. \url{https://doi.org/10.1109/ic3it69043.2026.11567661}
\item[{[28]}] \hypertarget{ref:28}{}R. Gao, J. Xu, Y. Liu, and Y. Zhu, "Optimized Wind Power Forecasting with Error Correction and Historical Credibility," 2025 4th International Conference on Renewable Energy and Electrical Technology (ICREET), 2025. \url{https://doi.org/10.1109/icreet68688.2025.00015}
\item[{[29]}] \hypertarget{ref:29}{}M. Savadkoohian and N. Javadian, "An Integrated Approach for Energy Price Forecasting and Optimal Portfolio Selection Using Artificial Neural Networks and Genetic Algorithm," 2025 11th International Conference on Signal Processing and Intelligent Systems (ICSPIS), 2025. \url{https://doi.org/10.1109/icspis68676.2025.11551656}
\item[{[30]}] \hypertarget{ref:30}{}J. Bi et al., "Multivariate Resource Usage Prediction With Frequency-Enhanced and Attention-Assisted Transformer in Cloud Computing Systems," IEEE Internet of Things Journal, 2024. \url{https://doi.org/10.1109/jiot.2024.3395610}
\item[{[31]}] \hypertarget{ref:31}{}S. Sai, A. K. Giri, and V. Chamola, "A novel hybrid random convolutional kernels model for price volatility forecasting of precious metals," Expert Systems, 2024. \url{https://doi.org/10.1111/exsy.13738}
\item[{[32]}] \hypertarget{ref:32}{}C. Pan, Q. Tan, and B. Qin, "A new method of wind speed prediction based on weighted optimal fuzzy c-means and modular extreme learning machine," Wind Engineering, 2018. \url{https://doi.org/10.1177/0309524x18779337}
\item[{[33]}] \hypertarget{ref:33}{}M. Yi, W. Xie, and L. Mo, "Short-Term Electricity Price Forecasting Based on BP Neural Network Optimized by SAPSO," Energies, 2021. \url{https://doi.org/10.3390/en14206514}
\item[{[34]}] \hypertarget{ref:34}{}F. Cai et al., "Harnessing Intrinsic Noise in Memristor Hopfield Neural Networks for Combinatorial Optimization," arXiv, 2019. \url{https://doi.org/10.48550/arxiv.1903.11194}
\item[{[35]}] \hypertarget{ref:35}{}A. Ismail and H. Pham, "Robust Markowitz mean-variance portfolio selection under ambiguous covariance matrix *," arXiv, 2016. \url{https://doi.org/10.48550/arxiv.1610.06805}
\item[{[36]}] \hypertarget{ref:36}{}L. Xia and S. Ma, "Global Algorithms for Mean-Variance Optimization in Markov Decision Processes," arXiv, 2023. \url{https://doi.org/10.48550/arxiv.2302.13710}
\item[{[37]}] \hypertarget{ref:37}{}L. Xia and Z. Yu, "Mean-Variance Optimization and Algorithm for Finite-Horizon Markov Decision Processes," arXiv, 2025. \url{https://doi.org/10.48550/arxiv.2507.22327}
\item[{[38]}] \hypertarget{ref:38}{}S. Nayak, "HQFS: Hybrid Quantum Classical Financial Security with VQC Forecasting, QUBO Annealing, and Audit-Ready Post-Quantum Signing," arXiv, 2026. \url{https://doi.org/10.48550/arxiv.2602.16976}
\end{itemize}
\endgroup

\end{document}